\documentclass[a4paper]{article}
\pdfoutput=1
\usepackage[T1]{fontenc}
\usepackage{lmodern}
\usepackage[margin=2.5cm]{geometry}
\usepackage{amsmath,amssymb,amsthm}
\usepackage{booktabs}
\usepackage[linesnumbered,ruled,vlined]{algorithm2e}
\usepackage{authblk}
\usepackage[hidelinks]{hyperref}
\usepackage{orcidlink}
\hypersetup{
  pdftitle={Induced and Isometric Path Cover and Partition on Distance-Hereditary and Chain Graphs},
  pdfauthor={Gautam K. Das and Kamal Santra},
  pdfkeywords={induced path, isometric path, path cover, path partition, distance-hereditary graph, cograph, chain graph}
}

\newtheorem{theorem}{Theorem}
\newtheorem{lemma}[theorem]{Lemma}
\newtheorem{corollary}[theorem]{Corollary}
\newcommand{\indpc}{\operatorname{ipc}_{\mathrm{ind}}}
\newcommand{\indpp}{\operatorname{ipp}_{\mathrm{ind}}}
\newcommand{\isopc}{\operatorname{ipc}_{\mathrm{iso}}}
\newcommand{\isopp}{\operatorname{ipp}_{\mathrm{iso}}}

\title{Induced and Isometric Path Cover and Partition on Distance-Hereditary and Chain Graphs}
\author{Gautam K. Das\thanks{gkd@iitg.ac.in}\,}
\author{Kamal Santra\,\orcidlink{0009-0006-5997-1452}\thanks{kamal.7.2013@gmail.com, kamal.santra@iitg.ac.in}}
\affil{Department of Mathematics, Indian Institute of Technology Guwahati\\
Guwahati 781039, Assam, India}
\date{}

\begin{document}
\maketitle
\begin{abstract}
How many induced paths are needed to cover the vertices of a graph, and how many are needed if the paths must be disjoint? We give a dynamic program that constructs a minimum cover or partition of an $n$-vertex distance-hereditary graph in $O(n^9)$ time. Every induced path in such a graph is a shortest path, so the algorithms also solve the isometric variants. At a cut of a binary decomposition, the algorithm counts the unfinished path fragments of each of three types. These counts suffice even when different paths of a cover share vertices. On cographs the state reduces to two counters, and both problems can be solved in $O(n^5)$ time. For chain graphs, we use the canonical partitions of Chakraborty et al. Once four path counts are fixed, the remaining feasible choices for a partition form an interval. This gives an $O(n^4)$ algorithm for partition and, by also optimizing the number of copies of an extremal vertex, an $O(n^5)$ algorithm for cover.
\end{abstract}


\section{Introduction}\label{sec:introduction}

An induced path has no edge between nonconsecutive vertices. An isometric path is a shortest path between its endpoints. Given a graph $G$, we ask for a smallest family of paths of either kind that covers $V(G)$. In a cover the paths may overlap. In a partition every vertex lies on exactly one path.

In the game of Cops and Robber, a single cop can guard an isometric path. An isometric path cover therefore gives an upper bound on the cop number~\cite{ChakrabortyEtAl2022}. For a tree $T$, Johnson and Leal Duarte~\cite{JohnsonLealDuarte1999} showed that the minimum number of disjoint paths covering $T$ equals the maximum multiplicity of an eigenvalue of a real symmetric matrix whose graph is $T$. Every path in a tree is induced and isometric. Path covers also arise in program testing, where the paths are directed~\cite{NtafosHakimi1979}.

The star $K_{1,4}$ illustrates why cover and partition need separate treatment. Two paths suffice to cover it. Each joins a different pair of leaves through the centre. In a partition only one path can use the centre, so at least two leaves must form singleton paths. Thus the minimum partition has three paths. The difficulty in passing from a cover to a partition is that removing a shared internal vertex can split a path in two.

\subsection*{Related work}
Le et al.~\cite{LeLeMuller2003} studied the complexity of partitioning a graph into induced paths or cycles, including partitions into two induced paths. Pan and Chang gave algorithms for isometric path cover on block graphs~\cite{PanChang2005} and induced path partition on graphs with special block structures~\cite{PanChang2007}. Chakraborty et al.~\cite{ChakrabortyEtAl2022} studied isometric path cover on chordal graphs and related classes.

Chakraborty et al.~\cite{ChakrabortyEtAl2024,ChakrabortyEtAl2026} gave explicit polynomial-time algorithms for both problems on cographs and chain graphs. They asked for faster algorithms and for other graph classes on which the problems can be solved in polynomial time~\cite[Section~6]{ChakrabortyEtAl2024}. Table~1 of their journal article~\cite{ChakrabortyEtAl2026} reports $O(n^6)$ time for partition and $O(n^8)$ for cover on chain graphs. Their partition proof enumerates six counters and allows $O(n)$ time to check each tuple, giving $O(n^7)$ time. The vertex count on one side of the bipartition determines the sixth counter from the other five. This yields the $O(n^6)$ bound in their table. Trying all pairs of multiplicities for the two extremal vertices then gives $O(n^8)$ for cover. For cographs their cotree algorithm takes $O(n^{10})$ time for either problem.

Hung and Chang~\cite{HungChang2007} gave a polynomial-time algorithm for partitioning a distance-hereditary graph into the fewest ordinary paths. Requiring each path to be induced changes the problem even on a clique. A clique has a spanning path, while an induced path in it has at most two vertices.

\subsection*{Distance-hereditary graphs and chain graphs}
Distance-hereditary graphs are precisely the graphs in which every induced path is a shortest path~\cite{Howorka1977,BandeltMulder1986}. They include block graphs, cographs and chain graphs, but place no bound on the length of an induced path. For example, attaching a pendant path to a vertex of a $4$-cycle preserves distance heredity and produces arbitrarily long induced paths. Once the pendant path has at least two edges, the resulting graph lies outside all three subclasses. Its $4$-cycle is a noncomplete block, and it contains an induced $P_5$, which is forbidden in both cographs and chain graphs.

A general theorem of Rao~\cite[Theorem~9 and Corollary~10]{Rao2007} already implies polynomial-time solvability on distance-hereditary graphs. Given a bounded-width clique expression and a fixed monadic second-order property $\varphi(X)$ using vertex-set quantification, Rao's algorithm determines which integers $k$ admit a partition into $k$ sets, each satisfying $\varphi(X)$ in the ambient graph. For path partition, take $\varphi(X)$ to mean that $G[X]$ is a path. One can express this by requiring that $X$ be a singleton or that $G[X]$ be connected with two vertices of degree one and all others of degree two. For cover, require that $X$ be contained in some vertex set inducing a path. Assigning each vertex of a cover to a path containing it and discarding empty parts gives such a partition. Conversely, a witnessing path for each part gives a cover. Thus the minimum number of parts for this second predicate equals the path cover number. Distance-hereditary graphs admit a clique expression with three labels that can be constructed in linear time~\cite{GolumbicRotics2000}. Our aim is to give explicit running times by tracking the pieces of individual paths at a cut.

We use the binary twin-set decomposition of Chang et al.~\cite{ChangHsiehChen1997}. Across each decomposition cut, the edges form a complete bipartite graph between the exposed vertices on the two sides. An induced path uses at most two of these edges. With two crossings, it leaves two anticomplete pieces on one side that are to be joined through a single vertex on the other. Keeping such a pair together is what allows the algorithm to forget the identities of its endpoints. Three counters suffice for all unfinished paths. At a true-twin node, the sum of two transition parameters determines their effect on the parent, and an interval test decides whether this sum is feasible.

Chain graphs have a bipartition whose neighbourhoods are nested on each side. They are distance-hereditary, and every induced path has at most four vertices. Their nested ordering allows a more direct algorithm than the general decomposition method. The canonical partitions of Chakraborty et al.~\cite{ChakrabortyEtAl2024} use only a few path types in prescribed positions. We eliminate one counter using the number of vertices on one side and choose another counter directly from its feasible interval. For covers, their normalization permits repeated use of only two extremal vertices. We optimize one of these multiplicities together with the partition counters.

\subsection*{Our results}
Theorem~\ref{thm:dh-runtime} gives an $O(n^9)$ algorithm for each problem on distance-hereditary graphs. The cover bound relies on a choice of optimum. Among all minimum covers, take one with the fewest vertex occurrences. Every endpoint then belongs to a single path, since a shared endpoint could be deleted. This observation bounds the number of unfinished paths of two of the three types at a cut. For cographs, we use a cotree. Every vertex of a subgraph belongs to its frontier, so only two counters are needed. At a join we can process a whole interval of choices at once, reducing the running time to $O(n^5)$ for each problem (Corollary~\ref{cor:cograph}).

On chain graphs we construct a minimum partition in $O(n^4)$ time and a minimum cover in $O(n^5)$ time (Theorem~\ref{thm:chain-faster-main}). Table~\ref{tab:results} collects the running times. In each case the algorithm returns the paths themselves, and the same bounds hold for isometric paths (Corollaries~\ref{cor:dh-induced} and~\ref{cor:chain-isometric-faster}).

\begin{table}[t]
	\centering
	\caption{Running times for constructing a minimum path cover or partition of an $n$-vertex graph. Each bound applies to both induced and isometric paths.}
	\label{tab:results}
	\begin{tabular}{@{}lcc@{}}
		\toprule
		Graph class & Path cover & Path partition \\
		\midrule
		Distance-hereditary & $O(n^9)$ & $O(n^9)$ \\
        Cograph & $O(n^5)$ & $O(n^5)$ \\
		Chain & $O(n^5)$ & $O(n^4)$ \\
		\bottomrule
	\end{tabular}
\end{table}

Section~\ref{sec:preliminaries} gives the definitions and notation. Section~\ref{sec:dh} develops the distance-hereditary and cograph algorithms, and Section~\ref{sec:chain-faster} gives the faster chain-graph algorithms.

\section{Preliminaries}\label{sec:preliminaries}

All graphs are finite, simple, and undirected. For a graph $G=(V,E)$, write $n=|V|$ and $m=|E|$. The open neighbourhood of a vertex $v$ is $N_G(v)=\{u\in V:uv\in E\}$, and its closed neighbourhood is $N_G[v]=N_G(v)\cup\{v\}$. For $X\subseteq V$, let $N_G[X]=\bigcup_{x\in X}N_G[x]$ and $N_G(X)=N_G[X]\setminus X$. The induced subgraph on $X$ is $G[X]$. We omit the subscript when the graph is clear. Two disjoint vertex sets are \emph{anticomplete} if no edge joins them, and are \emph{complete to each other} if every possible edge between them is present.

A path $P=(v_0,\ldots,v_\ell)$ has distinct vertices and edges $v_{i-1}v_i$ for $1\leq i\leq\ell$. Its length is $\ell$, its order is $\ell+1$, and its endpoints are $v_0$ and $v_\ell$. A singleton is a path of length zero. The path is \emph{induced} if $G[V(P)]$ has exactly the edges of $P$, and is \emph{isometric} if $\ell=d_G(v_0,v_\ell)$, where $d_G$ denotes graph distance. Every subpath of an isometric path is shortest between its endpoints. In particular, every isometric path is induced.

An \emph{induced path cover} is a family $\mathcal P$ of induced paths with $\bigcup_{P\in\mathcal P}V(P)=V(G)$. It is an \emph{induced path partition} if the sets $V(P)$ are also pairwise disjoint. Isometric covers and partitions require isometric paths instead. Denote their minimum sizes by $\indpc(G)$, $\indpp(G)$, $\isopc(G)$, and $\isopp(G)$, respectively. The corresponding decision problem asks whether the relevant minimum is at most a given integer $k$. Singleton paths give a feasible solution of size at most $n$. All four minima are zero for the empty graph. We have $\indpc(G)\leq\indpp(G)$ and $\isopc(G)\leq\isopp(G)$ because every partition is a cover. Also, $\indpc(G)\leq\isopc(G)$ and $\indpp(G)\leq\isopp(G)$ because every isometric path is induced.

All four parameters are additive over connected components. Each path lies in a single component, and the union of optimal families for the components is optimal for the whole graph.

A graph $G$ is \emph{distance-hereditary} if $d_H(u,v)=d_G(u,v)$ for every connected induced subgraph $H$ and all $u,v\in V(H)$. Equivalently, every induced path in $G$ is isometric~\cite{Howorka1977,BandeltMulder1986}. The forward implication follows by taking $H$ to be the subgraph induced by a path. For the converse, a shortest path in a connected induced subgraph is induced in that subgraph and hence in $G$. If it is isometric in $G$, the two distances agree. Thus $\indpc(G)=\isopc(G)$ and $\indpp(G)=\isopp(G)$ on distance-hereditary graphs.

Distinct vertices $u,v$ are \emph{false twins} if $N(u)=N(v)$, and \emph{true twins} if $N[u]=N[v]$. False twins are nonadjacent and true twins are adjacent. A vertex of degree one is \emph{pendant}. Connected distance-hereditary graphs can be built from one vertex by pendant and twin additions~\cite{BandeltMulder1986}. Our dynamic program uses the related binary decomposition of Chang et al.~\cite{ChangHsiehChen1997}, in which each node has a designated set of vertices exposed to the rest of the graph. Section~\ref{sec:dh-decomp} defines its operations.

A \emph{cograph} has no induced path on four vertices. Equivalently, it can be built from singletons by disjoint union and complete join, where a complete join adds all edges between the two input graphs. Cographs are distance-hereditary. A \emph{chain graph} is a bipartite graph $G=(A\uplus B,E)$ with nested neighbourhoods in each part. Equivalently, it is a bipartite graph with no induced $2K_2$. The path $P_4$ and the triangle $K_3$ show that neither class contains the other. The former is a chain graph, and the latter is a cograph.

An induced path in a chain graph has at most four vertices, since vertices in positions one, two, four, and five of an induced $P_5$ would induce $2K_2$. Every such path is isometric. This is immediate for lengths zero, one, and two. A path of length three has endpoints in opposite parts, and a shorter path between them could only be an edge, which would be a chord. Chain graphs are therefore distance-hereditary, and their induced and isometric parameters agree.

We use the word-RAM model with words of $O(\log n)$ bits. All counters and finite stored values are polynomially bounded, so arithmetic and comparisons take constant time. An infeasible state has value $+\infty$. The stated bounds include obtaining the required ordering or decomposition from the input graph.

\section{Exact algorithms on distance-hereditary graphs}\label{sec:dh}

We work on a connected component of order $n$ and size $m$. Both algorithms use the same decomposition and the same rules for joining path fragments. They differ in the leaf tables, where a cover may use several occurrences of a vertex, and in the bounds on the counters passed to a parent. Lemma~\ref{lem:dh-private-ends} gives the bound needed for covers.

\subsection{A binary decomposition}\label{sec:dh-decomp}

We use the binary decomposition of Chang et al.~\cite{ChangHsiehChen1997}. A node $t$ represents an induced subgraph $G_t$ and a designated set $S_t$, called its \emph{frontier}. A leaf represents one vertex $v$, with $V(G_t)=S_t=\{v\}$. For children $t_1,t_2$, write $G_i=G_{t_i}$ and $S_i=S_{t_i}$. The parent is formed by one of three operations.

\begin{enumerate}
	\item A \emph{false-twin operation}, $G_1\odot G_2$, takes their disjoint union and sets $S_t=S_1\cup S_2$.
	\item A \emph{true-twin operation}, $G_1\otimes G_2$, adds every edge between $S_1$ and $S_2$ and sets $S_t=S_1\cup S_2$.
	\item An \emph{attachment operation}, $G_1\oplus G_2$, adds the same edges but sets $S_t=S_1$. Thus only the left frontier remains available for later attachments.
\end{enumerate}

Every connected distance-hereditary graph admits such a decomposition. It has $n$ leaves and $2n-1$ nodes and can be constructed in $O(n+m)$ time~\cite{ChangHsiehChen1997}. Intermediate graphs need not be connected. The designated frontier vertices have identical neighbours outside $G_t$, although their neighbourhoods within $G_t$ may differ.

\begin{lemma}[Interface property]\label{lem:dh-interface}
	For every node $t$, no vertex of $G_t-S_t$ has a neighbour outside $G_t$, and all vertices of $S_t$ have the same neighbours outside $G_t$. Consequently, the edges leaving $G_t$ form a complete bipartite graph between $S_t$ and $X_t=N_G(S_t)\setminus V(G_t)$, possibly with $X_t=\varnothing$.
\end{lemma}

\begin{proof}
	Above $t$, new edges are added only through the current frontier. A vertex of $G_t-S_t$ never returns to a frontier and therefore acquires no outside neighbour. The vertices of $S_t$ are treated together at every ancestor, either acquiring the same new neighbours or being forgotten together at an attachment. This proves both assertions.
\end{proof}

\subsection{The possible path fragments}

For a vertex set $X$, an \emph{$X$-trace} of a path is a maximal subpath contained in $X$.

\begin{lemma}[Crossing a complete interface]\label{lem:split-crossing}
	Let $(X,Y)$ partition $V(G)$, with $E(X,Y)=\{ab:a\in A,b\in B\}$ for some $A\subseteq X$ and $B\subseteq Y$. An induced path uses at most two edges of this interface. If it uses one crossing edge, its two traces each contain exactly one interface vertex, at an endpoint. If it uses two crossing edges, then one side contributes a singleton interface vertex and the other contributes two vertex-disjoint, mutually anticomplete traces, each with exactly one interface vertex at an endpoint.
\end{lemma}

\begin{proof}
	After possibly interchanging $X$ and $Y$, orient the path so that its first crossing goes from $X$ to $Y$. If there were a third crossing, the $X$-endpoint of the first crossing would be adjacent to the $Y$-endpoint of the third, giving a chord. With one crossing, any additional interface vertex in either trace would be adjacent to the interface endpoint on the other side and again give a chord.

	With two crossings, interchange the two sides if necessary so that the path starts in $X$. Write the crossing edges as $a_1b_1$ and $b_2a_2$. If $b_1\neq b_2$, the edge $a_1b_2$ is a chord. Hence $b_1=b_2$, and the intervening $Y$-trace is a singleton. Each $X$-trace has exactly one vertex of $A$, for otherwise the singleton has a nonconsecutive neighbour. Finally, any edge between the two $X$-traces is a chord. Thus the traces are mutually anticomplete.
\end{proof}

At node $t$, a \emph{port} is an induced path $Q$ of $G_t$ with $V(Q)\cap S_t=\{a\}$, where $a$ is an endpoint. It is a \emph{singleton port} if $Q=\{a\}$ and a \emph{nontrivial port} otherwise. A \emph{double port} consists of two vertex-disjoint, mutually anticomplete ports. Its two paths, called its arms, can be joined through a common neighbour outside $G_t$ if that neighbour is adjacent to their frontier endpoints and to no other vertex of either arm. A \emph{completed path} is an induced path of $G_t$ that we have decided not to extend.

A partial partition consists of completed paths, ports, and double ports whose vertex sets partition $V(G_t)$. A partial cover is an indexed family of these objects whose union is $V(G_t)$. Distinct occurrences may share vertices or even have identical vertex sets. The two arms of one double port must still be vertex-disjoint and mutually anticomplete. An edge between the interiors of the arms would be a chord after joining, even if their frontier endpoints were nonadjacent.

A single counter suffices for double ports because a pair of arms can be formed where their frontier endpoints first meet in the decomposition.

\begin{lemma}[Where a double port is formed]\label{lem:atomic-double}
	Every double port at $t$ can be formed by pairing two ordinary ports at a false-twin node in the subtree rooted at $t$ and then passing the pair unchanged to $t$. Thus the arm types need not be recorded.
\end{lemma}

\begin{proof}
	Let $a_1,a_2\in S_t$ be the frontier endpoints of its arms $Q_1,Q_2$, and let $s$ be the lowest common ancestor of their leaves. Since both endpoints remain in $S_t$, they belong to the frontier at every intervening node. The operation at $s$ cannot be an attachment, which retains only one child's frontier. It cannot be a true-twin operation either, since $a_1$ and $a_2$ are nonadjacent. Therefore $s$ is a false-twin node.

	Both arms lie entirely in $G_s$. Otherwise, the first edge of an arm leaving $G_s$ reaches a vertex adjacent to every vertex of $S_s$, including the other arm's endpoint. This contradicts mutual anticompleteness. Since the two children of $s$ are anticomplete and each arm is connected, the arms lie in different children. At each intervening node the frontier containing the two endpoints is retained as a whole, so $S_s\subseteq S_t$. Hence each arm has exactly one vertex in its child's frontier and is already an ordinary port there.

	Pair the two arms at $s$ and carry them unchanged to $t$. Above their creation, any extension of one arm through an outside vertex would meet a neighbour of both frontier endpoints, violating mutual anticompleteness while the pair remains exposed. The pair can instead be joined through an opposite singleton, or its arms can be completed separately. Neither choice depends on whether an arm is a singleton.
\end{proof}

\subsection{Three-counter tables}

A state is $(u_0,u_1,q)$, where $u_0$ counts singleton ports, $u_1$ counts nontrivial ports, and $q$ counts double ports. For either problem, $F_t(u_0,u_1,q)$ is the minimum number of completed paths in a partial solution with these counts. Infeasible entries have value $+\infty$. Counts alone suffice because every interface joins all frontier vertices on one side to all frontier vertices on the other.

We \emph{close} an ordinary port by adding one completed path and decreasing its counter by one. We may also close a double port as two completed paths, decreasing $q$ by one and adding two to the value. Apply these relaxations after initialization and after combining child tables. Processing states in decreasing order of $u_0+u_1+q$ performs all such relaxations in $O(n^3)$ time per table.

For partition, initialize a leaf with $F_t(1,0,0)=0$. Closing its port gives $F_t(0,0,0)=1$. For cover, initialize $F_t(r,0,0)=0$ for $1\leq r\leq n$, as well as $F_t(0,0,0)=1$. Here the $r$ ports are distinct occurrences of the same leaf vertex in different covering paths.

For cover we retain an entry of value $c$ only when $c+u_0+u_1+q\leq n$. This counts its represented path objects, with a double port counted once. The restriction of a cover of at most $n$ paths has at most $n$ objects at every node, by Lemma~\ref{lem:split-crossing}. Since singleton paths always give a cover of size $n$, the bound preserves an optimum. In partition, vertex-disjointness already bounds every counter by $n$.

\subsection{Transitions}

Consider child states $X=(x_0,x_1,q_x)$ and $Y=(y_0,y_1,q_y)$ with values $c_x,c_y$. For $Z=(z_0,z_1,q_z)$, let $I_Z(m)$ be the integer interval $[\max\{0,m-z_1\},\min\{m,z_0\}]$. It records the possible numbers of singleton ports among $m$ selected ordinary ports. An interval is empty if its lower endpoint exceeds its upper endpoint. The sum of two integer intervals is again an integer interval, whose endpoints are the sums of the corresponding endpoints.

Each transition below updates its parent entry with the smallest candidate value. It is followed by the closing relaxations. The formulas apply to both partition and cover.

\subsection*{False-twin operation}

Choose $m$ ordinary ports from each child and pair them across the two anticomplete child graphs. If $k\in I_X(m)+I_Y(m)$ is the total number of selected singleton ports, the resulting state is $(x_0+y_0-k,x_1+y_1-2m+k,q_x+q_y+m)$, with candidate value $c_x+c_y$. Enumerate $0\leq m\leq\min\{x_0+x_1,y_0+y_1\}$ and all such $k$. The new pairs are double ports, so no path is completed.

\subsection*{Combining two counters at a true-twin node}

One can complete a left double port through a right singleton, complete a right double port through a left singleton, and concatenate ordinary ports across the interface. Every resulting path is induced. A double-port join uses its anticomplete arms and an opposite singleton. An ordinary-port join uses just one frontier vertex from each child, so it acquires no extra crossing edge. These paths contain at least two parent frontier vertices and must be completed.

Let $\alpha$ count left double-port joins, $\beta$ count right double-port joins, $m$ count ordinary-port joins, and $k$ count the singleton ports used in these $m$ ordinary joins. The parent depends on $\alpha,\beta$ only through $s=\alpha+\beta$. It is $(x_0+y_0-s-k,x_1+y_1-2m+k,q_x+q_y-s)$, with candidate value $c_x+c_y+s+m$.

We therefore enumerate only $(s,m,k)$ and test its feasibility in constant time. It suffices to use $0\leq s\leq q_x+q_y$, $0\leq m\leq\min\{x_0+x_1,y_0+y_1\}$, and $0\leq k\leq2m$. Set $\alpha_L=\max\{0,s-q_y\}$ and $\alpha_U=\min\{s,q_x\}$. If $i$ counts the selected left singleton ports in the ordinary joins, set $i_L=\max\{0,m-x_1,k-m\}$ and $i_U=\min\{m,k-\max\{0,m-y_1\}\}$.

\begin{lemma}\label{lem:dh-aggregate}
	A triple $(s,m,k)$ is feasible if and only if the intervals $[\alpha_L,\alpha_U]$ and $[i_L,i_U]$ are nonempty and $[i_L-\alpha_U,i_U-\alpha_L]\cap[k-y_0,x_0-s]\neq\varnothing$.
\end{lemma}

\begin{proof}
	The bounds on $\alpha$ ensure that $\alpha$ left double ports and $\beta=s-\alpha$ right double ports are available. The ordinary joins use $i$ left singleton ports, $m-i$ left nontrivial ports, $k-i$ right singleton ports, and $m-k+i$ right nontrivial ports. The bounds on $i$ make all four counts nonnegative and ensure that each child has enough nontrivial ports.

	Those remaining capacities are $\beta+i\leq x_0$ and $\alpha+k-i\leq y_0$. Writing $d=i-\alpha$, they become $k-y_0\leq d\leq x_0-s$. The possible differences of integers in the two intervals are precisely $[i_L-\alpha_U,i_U-\alpha_L]$. This proves the test.

	For reconstruction, choose $d$ in the intersection and put $\alpha=\max\{\alpha_L,i_L-d\}$, $i=\alpha+d$, and $\beta=s-\alpha$. The interval test guarantees all required bounds. Thus a feasible distribution is recovered in constant time.
\end{proof}

Thus a single loop over $s$ accounts for both directions of a double-port join.

\subsection*{Attachment operation}

At an attachment the parent retains only the left frontier. A right port that will not take part in a join must therefore be closed in the right child. Each remaining right double port must be joined through a left singleton, so require $q_y\leq x_0$. Choose $0\leq\alpha\leq\min\{q_x,y_0\}$ left double ports to join through right singletons. Put $x'_0=x_0-q_y$ and $m=y_0-\alpha+y_1$.

All $m$ remaining right ordinary ports must be joined to left ordinary ports. Let $a$ count the selected left singletons, so $a\in[\max\{0,m-x_1\},\min\{m,x'_0\}]$. A join involving a left singleton produces a nontrivial parent port because its unique retained frontier vertex remains an endpoint. A join involving a left nontrivial port completes a path, because that frontier vertex becomes internal. The parent state is $(x'_0-a,x_1-m+2a,q_x-\alpha)$, with candidate value $c_x+c_y+q_y+\alpha+m-a$.

A left double port joined through a right singleton is also completed. Although the singleton is forgotten, the joined path has two retained frontier vertices, so any further attachment would create a chord. All other left objects are passed unchanged.

\subsection{Correctness}

\begin{lemma}\label{lem:dh-correctness}
	For partition, each table entry is the minimum number of completed paths among all partial partitions with its state. For cover, the same assertion holds among partial covers with at most $n$ represented objects.
\end{lemma}

\begin{proof}
	We induct on the decomposition tree. The leaf initialization and closing relaxations have the stated meanings.

	For soundness, ordinary ports joined across a complete interface have exactly one frontier vertex on each side. Thus their joining edge is the only edge between the two paths, and their concatenation is induced. A double port joined through an opposite singleton is also induced, because its arms are mutually anticomplete and each arm has only one frontier vertex. Pairing ordinary ports at a false-twin node produces vertex-disjoint, anticomplete arms. The transition formulas count exactly the paths completed by these operations.

	For partition, each operation uses distinct objects from vertex-disjoint children, so every vertex is used exactly once. For cover, different objects may share vertices within a child, but no join creates a repeated vertex in a single path. Ordinary joins use opposite child graphs, and the arms of an existing double port are disjoint. The represented objects continue to cover every processed vertex. Thus the resulting family covers $G_t$.

	For completeness, take any feasible partial solution at a parent and restrict its objects to the children. A completed path crossing the child interface uses either one crossing edge, giving two ordinary child ports, or two crossing edges, giving a double port and an opposite singleton. These are exactly the join operations above, by Lemma~\ref{lem:split-crossing}.

	At a false-twin node, every connected path is contained in one child. A parent double port is either inherited from one child or formed by pairing one ordinary port from each child. Lemma~\ref{lem:atomic-double} shows that inherited pairs can be formed earlier and passed unchanged.

	At a true-twin node, an ordinary parent port cannot cross the interface, since it would contain two parent frontier vertices. A parent double port cannot have arms in different children, since their frontier endpoints would be adjacent. By Lemma~\ref{lem:atomic-double}, its arms are inherited together from one child. All crossing completed paths are therefore accounted for by double-port joins or ordinary joins. Lemma~\ref{lem:dh-aggregate} enumerates exactly their possible resource counts.

	At an attachment node, an ordinary parent port that crosses the interface must have a left singleton trace, since otherwise the retained frontier vertex would be internal to the path. A crossing path with two left traces contains two parent frontier vertices, and one with two right traces has an internal retained left vertex. Such paths are completed. A parent double port is inherited unchanged from the left child by Lemma~\ref{lem:atomic-double}. Right objects that do not cross are already completed, and closing relaxations account for them. These are precisely the attachment transitions.

	This argument concerns each object separately and also applies when different covering objects overlap. Each parent object restricts to at most one object in either child. A path gives a completed path, a port, or a double port. A parent double port is either inherited in one child or split into one ordinary port per false-twin child. Hence restricting a cover with at most $n$ objects never violates the child bound. A cheaper child solution with the same counters supplies the same ports for the transition and can only reduce the number of completed paths. It therefore also satisfies the bound on the total number of objects. Thus the induction proves the claimed minima.
\end{proof}

For the unpruned tables of Lemma~\ref{lem:dh-correctness}, require every path to be completed at the root $r$. Then $F_r^{\mathrm{par}}(0,0,0)=\indpp(G)$ and $F_r^{\mathrm{cov}}(0,0,0)=\indpc(G)$. Lemma~\ref{lem:dh-private-ends} below shows that a local bound preserves this root optimum for cover.

\begin{algorithm}[t]
	\DontPrintSemicolon
	\KwIn{A distance-hereditary graph $G$ and a choice of cover or partition.}
	\KwOut{An optimal induced path family of the chosen kind.}
	Construct a binary decomposition for each connected component\;
	\For{each decomposition node $t$, in postorder}{
		Initialize its table to $+\infty$\;
		\eIf{$t$ is a leaf}{
			Initialize the singleton states for the chosen problem\;
		}{
			\For{each pair of available finite child entries}{
				Enumerate the transition parameters for the operation at $t$\;
				For a true-twin operation, use $(s,m,k)$ and Lemma~\ref{lem:dh-aggregate}\;
				Update each feasible parent state satisfying the cover object bound, and store its predecessor\;
			}
		}
		Apply the closing relaxations, retaining only entries satisfying the same cover object bound\;
        For cover, make only entries with $u_1+2q\leq |V(G_t)|$ available to the parent (Lemma~\ref{lem:dh-private-ends})\;
	}
	Recover the paths from state $(0,0,0)$ at each root\;
	\Return the union of the recovered families\;
	\caption{Path cover and path partition on distance-hereditary graphs}
	\label{alg:dh}
\end{algorithm}

\subsection{Running time and reconstruction}

For partition, disjointness bounds all three counters at $t$ by $n_t=|V(G_t)|$. For cover, the singleton counter can be large even when $G_t$ consists of one vertex. The other two counters admit local bounds.

\begin{lemma}\label{lem:dh-private-ends}
For path cover, the optimum is preserved if, after the closing relaxations at each node $t$, only states satisfying $u_1+2q\leq n_t$ are available to its parent, in addition to the bound on the number of objects.
\end{lemma}

\begin{proof}
Among the minimum covers, choose a cover $\mathcal P$ minimizing $\sum_{P\in\mathcal P}|V(P)|$. Each endpoint of a path in $\mathcal P$ belongs to that path alone. Indeed, if an endpoint occurs on a second path, we can delete that endpoint from its path and still cover the graph. This shortens a nontrivial path and preserves its inducedness. In the singleton case, we can discard the entire path, contradicting minimum cardinality.

Consider the restrictions of $\mathcal P$ to $G_t$ used in the completeness proof of Lemma~\ref{lem:dh-correctness}. Regard a path lying wholly inside $G_t$ as completed. By Lemma~\ref{lem:split-crossing}, a nontrivial ordinary port arises from a single crossing of the cut at $t$. Its endpoint away from the frontier is an endpoint of the original path. Each arm of a double port also contains an endpoint of its original path, including when the arm is a singleton. The two arms contain different endpoints of that path. Consequently, the nontrivial ports and the arms of the double ports account for $u_1+2q$ distinct vertices of $G_t$.

Apply the local test after the closing relaxations, before making the table available to the parent. The temporary table may thus contain states in which an additional nontrivial port is about to be closed. In the derivation of $\mathcal P$ given by Lemma~\ref{lem:dh-correctness}, the child entries used after closing are exactly the restrictions just described. They all pass the local test.

Inductively, the pruned table realizes the required restrictions at a cost no greater than their cost in $\mathcal P$. Using a cheaper child entry with the same counters does not affect the feasibility of the transition or the local counter bound. It can only decrease the total number of represented objects. Thus the all-closed root entry has value at most $|\mathcal P|$. Every entry retained by the pruned computation represents a valid partial cover by the soundness argument in Lemma~\ref{lem:dh-correctness}, so the root value is exactly $|\mathcal P|$.
\end{proof}

\begin{theorem}\label{thm:dh-runtime}
On an $n$-vertex distance-hereditary graph, a minimum induced path cover and a minimum induced path partition can each be constructed in $O(n^9)$ time.
\end{theorem}

\begin{proof}
For a fixed pair of child states, a false-twin transition enumerates $O(n^2)$ choices of $(m,k)$, an attachment enumerates $O(n^2)$ choices of $(\alpha,a)$, and a true-twin transition enumerates $O(n^3)$ choices of $(s,m,k)$. Each feasibility test and update takes constant time.

In the cover algorithm, retain the states of Lemma~\ref{lem:dh-private-ends}. The singleton counter is at most $n$, and the other two counters are at most $n_t$. Thus $t$ supplies $O(n n_t^2)$ entries to its parent. Compile a list of these entries after the closing relaxations and enumerate child pairs from these lists. At an internal node with child orders $n_1,n_2$, the cost of combining the tables is $O(n^5 n_1^2 n_2^2)$. For partition, there are $O(n_i^3)$ candidate states in child $i$ and at most $O((n_1+n_2)^3)$ choices per pair. The cost at this node is $O(n_1^3 n_2^3 (n_1+n_2)^3)$.

Both bounds are $O(n^7 n_1 n_2)$ since $n_1,n_2,n_1+n_2\leq n$. Each unordered pair of distinct leaves has exactly one lowest common ancestor, so the sum of $n_1n_2$ over the internal nodes is $\binom n2$. This gives $O(n^9)$ total time for each problem. Constructing the decomposition takes $O(n+m)$ time. Table initialization and the closing relaxations take $O(n^3)$ time per node and fit within the same total bound.

Store one predecessor per finite entry. For a closing relaxation, record the preceding state. States excluded by the local cover test may remain on a closure predecessor chain. Keep their records for reconstruction and exclude them from the list of entries considered by the parent. For a transition, record the child states and the chosen parameters. At a false-twin node, a split of $k$ between the two singleton selections can be recovered from the two integer intervals in constant time. At a true-twin node, Lemma~\ref{lem:dh-aggregate} recovers $\alpha,\beta,i$. With the counts fixed, any assignment of distinct objects of the specified types realizes the joins. The interface supplies the necessary edges, and the arms within each double port are already mutually anticomplete.

Starting at the all-closed root entry, follow the predecessors to recover the paths. At any one node there are at most $n$ successive closing steps, and a recovered family contains at most $n$ objects, each using at most $n$ vertices. Even if we copy the vertex lists at every such step, reconstruction fits within the $O(n^9)$ running time. For a disconnected graph, combine the families from its components. If their orders are $n_1,\ldots,n_k$, then $\sum_{i=1}^k n_i^9\leq n^9$.
\end{proof}

\begin{corollary}\label{cor:dh-induced}
On an $n$-vertex distance-hereditary graph, a minimum isometric path cover and a minimum isometric path partition can each be constructed in $O(n^9)$ time.
\end{corollary}

\begin{proof}
Every induced path in a distance-hereditary graph is isometric, and every isometric path is induced~\cite{BandeltMulder1986,Howorka1977}. Thus $\indpc(G)=\isopc(G)$ and $\indpp(G)=\isopp(G)$. The reconstructed families from Theorem~\ref{thm:dh-runtime} attain the corresponding isometric optima.
\end{proof}

\subsection{A two-counter algorithm for cographs}

In a cotree of a cograph, each internal node takes the disjoint union or the complete join of its children. These are the false-twin and true-twin operations with $S_t=V(G_t)$ at every node. Hence every ordinary port is a singleton, and a double port is simply a pair of nonadjacent vertices. This allows us to use the partition table for both problems.

\begin{corollary}\label{cor:cograph}
On an $n$-vertex cograph, a minimum induced path partition and a minimum induced path cover can both be constructed in $O(n^5)$ time. The same bound holds for isometric paths.
\end{corollary}

\begin{proof}
Consider a connected component and write $H_t(u,q)=F_t^{\mathrm{par}}(u,0,q)$. Thus $H_t(u,q)$ minimizes the number of completed paths when $u$ vertices and $q$ disjoint nonadjacent pairs are left available. At a union node, form $m$ new nonadjacent pairs by taking one available vertex from each child. Child states $(x,p)$ and $(y,q)$ give the parent state $(x+y-2m,p+q+m)$ for $0\le m\le\min\{x,y\}$, with no additional completed path.

At a join node, let $m$ count the new two-vertex paths and $s$ the new three-vertex paths. After reserving $m$ vertices on each side for the former, at most $\min\{p,y-m\}$ left pairs can use a right vertex as their middle, and at most $\min\{q,x-m\}$ right pairs can use a left vertex. These two choices use disjoint resources. Thus for each $0\le m\le\min\{x,y\}$, every integer $s$ from zero to the sum of these two bounds is feasible. The resulting state is $(x+y-2m-s,p+q-s)$, and the number of completed paths increases by $m+s$. The leaf states and closing operations are those of the partition algorithm.

At the root $r$, the partition number is $H_r(0,0)$. For cover, we use the characterization of Chakraborty et al.~\cite[Lemma~21]{ChakrabortyEtAl2024}. Every induced path of a cograph has at most three vertices. Assign each vertex of a cover to one path containing it and discard empty parts. Each part induces a path or consists of two nonadjacent vertices. Conversely, two nonadjacent vertices in a connected cograph have a common neighbour, since a shortest path of length at least three would contain an induced $P_4$. Each such pair can therefore be extended to a three-vertex path, even if its middle vertex also occurs in another path. The parts consisting of pairs are exactly the double ports allowed at the root. It follows that the cover number is $\min_q\{H_r(0,q)+q\}$. Predecessors recover the parts, and scanning the component supplies a common neighbour for each remaining pair.

It remains to evaluate the join updates efficiently. Fix child states $(x,p),(y,q)$ of values $a,b$, and an integer $s$ between zero and $p+q$. Since $\min\{A,B\}+\min\{C,D\}=\min\{A+C,A+D,B+C,B+D\}$, the feasibility condition above reduces to $0\le m\le M$, where
\[
 M=\min\bigl\{x,y,p+x-s,q+y-s,\lfloor(x+y-s)/2\rfloor\bigr\}.
\]
Skip this choice if $M<0$. Otherwise the new pair count $Q=p+q-s$ is fixed. The new singleton count $u=x+y-s-2m$ takes all values of one parity from $x+y-s-2M$ to $x+y-s$. Although the path count $c=a+b+s+m$ varies along this interval, $2c+u=W$ is constant, with $W=2(a+b)+x+y+s$.

For each triple $(Q,W,e)$, maintain a difference array indexed by $j$, where $u=2j+e$ and $e\in\{0,1\}$. Mark the inclusive interval of $j$ just obtained by incrementing its first entry and decrementing the entry after its last. This takes constant time per choice of the child states and $s$. After marking all intervals, take prefix sums along each array. A position is covered precisely when its prefix sum is positive. At each such position, minimize the entry for $(2j+e,Q)$ with the candidate $(W-2j-e)/2$. Apply the closing operations afterwards. All coordinates are $O(n_t)$ for a subtree of order $n_t$, since the underlying partial solutions are vertex-disjoint. Initializing the arrays and taking their prefix sums therefore takes $O(n_t^3)$ time.

At a union node we enumerate $m$ directly. At a join node we enumerate only $s$ for each pair of child states. With child orders $n_1,n_2$, both updates take $O(n_1^2n_2^2(n_1+n_2))$ time, including the array scan since $n_1+n_2\le 2n_1n_2$. This is $O(n_1n_2n^3)$, and the sum of $n_1n_2$ over the cotree is $\binom{n}{2}$. Summing over the cotree gives $O(n^5)$ time.

To recover the paths, first follow the closing predecessors at a node. When we reach an entry $(u,Q)$ produced by a join, scan the pairs of child entries. For such a pair, $s=p+q-Q$ and $m=(x+y-s-u)/2$ are forced. Keep a child-state pair for which $s$ and $m$ are feasible integers and $a+b+s+m$ equals the stored value. To construct the $s$ three-vertex paths, take $\min\{s,p,y-m\}$ left pairs and the remaining pairs from the right. At a union node $m=Q-p-q$ is likewise forced. This requires one scan of child entries at each visited internal node. A binary cotree can be constructed within the claimed bounds by recursively taking components of the graph or its complement and representing each union or join by binary nodes. Adding the solutions over components proves the result.
\end{proof}

\section{Faster algorithms for chain graphs}
\label{sec:chain-faster}

Our starting point is the normal form of Chakraborty et al.~\cite{ChakrabortyEtAl2024,ChakrabortyEtAl2026} for an optimal chain-graph partition. The number of vertices on one side determines one of its six counters. Once four more are fixed, we can read the best value of the last counter from a feasible interval. For cover, we can also choose the multiplicity of one extremal vertex without trying every value. We use the numbering of the MFCS paper~\cite{ChakrabortyEtAl2024} when referring to the normal form and its lemmas.

Throughout this section, $\indpc(G)$ and $\indpp(G)$ denote the minimum numbers of induced paths that cover and partition $V(G)$, respectively. A singleton is an allowed path. Different paths in a cover may share vertices. We first give the induced-path algorithms and then obtain the isometric versions as a corollary.

\begin{theorem}
	\label{thm:chain-faster-main}
	On an $n$-vertex chain graph, a minimum induced path partition can be found in $O(n^4)$ time, and a minimum induced path cover can be found in $O(n^5)$ time. Both algorithms return the paths of an optimal solution.
\end{theorem}

\subsection{Ordering and the canonical partitions}
\label{subsec:chain-canonical}

A chain graph is a bipartite graph with no induced $2K_2$. Its two parts admit orders with nested neighbourhoods. Every induced path has at most four vertices because the first two and last two vertices of an induced $P_5$ would induce a $2K_2$. Moreover, every induced path in a chain graph is isometric. This is immediate for paths of order at most three. The endpoints of an induced $P_4$ are nonadjacent and lie in opposite parts, so bipartiteness excludes a path of length two between them. Their distance is therefore three. These observations allow us to apply the normal-form theorem of Chakraborty et al. to induced path partitions.

First remove all isolated vertices and reserve a singleton for each of them. If no vertex remains, return these singletons. A chain graph has at most one component containing an edge, since edges from two different components would induce a $2K_2$. Thus the remaining graph is connected. Write its bipartition as $B=\{b_1,\ldots,b_r\}$ and $T=\{t_1,\ldots,t_m\}$, and put $N=r+m\leq n$. In this section, $r=|B|$ and $m=|T|$. Choose the orders so that $N(b_1)\subseteq\cdots\subseteq N(b_r)$ and $N(t_1)\supseteq\cdots\supseteq N(t_m)$. There is then a nondecreasing sequence $\lambda_1,\ldots,\lambda_m$ such that $b_it_j\in E(G)$ if and only if $i\geq\lambda_j$. Since there are no isolated vertices, $1=\lambda_1\leq\lambda_j\leq r$ for every $j$. The orders can be obtained by sorting the degrees within each part, since equal degrees give equal neighbourhoods. This preprocessing is within $O(n^2)$ time, including reading an adjacency matrix when that is the input representation.

We use Theorem~6 and the six counters in the proof of Lemma~13 of~\cite{ChakrabortyEtAl2024}. A path with two bottom vertices and one top vertex is called a $\Lambda$-path, and one with two top vertices and one bottom vertex is called a $V$-path. An induced $P_4$ is called an $N$-path. An optimal partition has either no $N$-path and at most one central edge, or a central family of $N$-paths with $\Lambda$- and $V$-paths in prescribed positions.

Write the six counters as $(p,a,q,c,d,h)$ in the form containing $N$-paths. They occur in the same order as the six parameters of~\cite[Lemma~13]{ChakrabortyEtAl2024}. Here $p$ counts initial bottom singletons, $a$ counts the $\Lambda$-paths before the $N$-family, $q\geq1$ counts the $N$-paths, $c$ and $d$ count the $\Lambda$- and $V$-paths inside that family, and $h$ counts the final $V$-paths. Put $C=2a+2q+2c+d$ and $D=a+2q+c+2d$. The paths are assigned as follows.

\begin{enumerate}
	\item The initial bottom singletons are $(b_1),\ldots,(b_p)$.
	\item For $1\leq i\leq a$, the outer $\Lambda$-path is $(b_{p+2i-1},t_i,b_{p+2i})$.
	\item For $1\leq i\leq q$, the $N$-path is $(b_{p+2a+i},t_{a+i},b_{p+C-q+i},t_{D-q+i})$.
	\item For $1\leq i\leq c$, the inner $\Lambda$-path is $(b_{p+2a+q+2i-1},t_{a+q+i},b_{p+2a+q+2i})$.
	\item For $1\leq i\leq d$, the inner $V$-path is $(t_{a+q+c+2i-1},b_{p+2a+q+2c+i},t_{a+q+c+2i})$.
	\item For $1\leq i\leq h$, the final $V$-path is $(t_{D+2i-1},b_{p+C+i},t_{D+2i})$.
	\item The remaining top vertices $t_{D+2h+1},\ldots,t_m$ are singletons.
\end{enumerate}

All counters other than $q$ are nonnegative. The side counts are $p+C+h=r$ and $D+2h\leq m$. The vertex blocks in this list are disjoint and exhaust the two sides when these counts hold. Hence the list is a partition precisely when every listed path is induced. In particular, the required missing chord of the $i$th $N$-path is $b_{p+2a+i}t_{D-q+i}\notin E(G)$. We derive all nonedge tests from these two endpoints.

The canonical placement above is the consequence of the cited normal-form theorem that we use. Chakraborty et al. proved this structural statement. We use it to optimize over the six counters. We write the missing-chord indices explicitly so that each nonedge test can be checked directly against its path.

\subsection{Constant-time tests for the fixed path families}
\label{subsec:chain-tests}

We state the tests for an arbitrary threshold sequence $\eta_1,\ldots,\eta_\ell$. This lets us use the same formulas for the original graph and for the augmented graphs needed for cover. Fix $a,q,c,d$, with $q\geq1$, and define $C$ and $D$ as above. Assume that $D\leq\ell$, so that all top indices in the fixed families are in range. In the five definitions below, a maximum over an empty set is $-\infty$.

\begin{enumerate}
	\item $A_1=\max_{1\leq i\leq a}(\eta_i-2i+1)$.
	\item $A_2=\max_{1\leq i\leq q}(\eta_{a+i}-2a-i)$.
	\item $A_3=\max_{1\leq i\leq c}(\eta_{a+q+i}-2a-q-2i+1)$.
	\item $A_4=\max_{1\leq i\leq d}(\eta_{a+q+c+2i}-2a-q-2c-i)$.
	\item $A_5=\max_{1\leq i\leq q}(\eta_{D-q+i}-C+q-i)$.
\end{enumerate}

Put $A=\max\{0,A_1,A_2,A_3,A_4,A_5\}$ and $B_0=\min_{1\leq i\leq q}(\eta_{D-q+i}-2a-i-1)$. The symbol $B_0$ is a numerical bound and is unrelated to the vertex set $B$.

\begin{lemma}
	\label{lem:chain-fixed-tests}
	Subject to the side counts and index bounds, all fixed families in the canonical placement are induced paths if and only if $A\leq p\leq B_0$. The final $V$-family is valid if and only if $P_D(h)\leq p+C$, where $P_D(0)=-\infty$ and $P_D(h)=\max_{1\leq i\leq h}(\eta_{D+2i}-i)$ for $h\geq1$.
\end{lemma}

\begin{proof}
	For a $\Lambda$-path it suffices to test its edge to the earlier bottom vertex. For a $V$-path it suffices to test its edge to the later top vertex. Neighbourhood inclusion supplies the other edge. These tests give $A_1,A_3,A_4$, respectively, for the outer $\Lambda$-, inner $\Lambda$-, and inner $V$-families.

	For the $i$th $N$-path, its first and last edges give $A_2$ and $A_5$. Its middle edge follows from its first edge, since $p+C-q+i>p+2a+i$. The only remaining possible chord is between its endpoints. Their nonadjacency is equivalent to $p+2a+i<\eta_{D-q+i}$, or $p\leq\eta_{D-q+i}-2a-i-1$. Taking the minimum gives $B_0$. The other two nonconsecutive pairs lie within the bipartition classes and are nonedges automatically.

	Finally, the stronger edge of the $i$th final $V$-path exists exactly when $\eta_{D+2i}\leq p+C+i$. Taking the maximum of $\eta_{D+2i}-i$ over the family gives the stated condition. The convention at $h=0$ makes the condition vacuous when the family is empty.
\end{proof}

All values $A_1,\ldots,A_5$ and $B_0$ can be found in constant time after quadratic preprocessing of $\eta$. Specifically, store all interval minima and maxima of the sequences $\eta_j-j$ and $\eta_j-2j$, together with $\eta_{2j}-j$ and $\eta_{2j+1}-j$ on their valid index ranges. Every test above is an interval extremum in one of these sequences plus a constant. For example, $A_3$ is the maximum of $\eta_j-2j$ over $a+q+1\leq j\leq a+q+c$, plus $q+1$. For $A_4$, write $a+q+c=2k+\varepsilon$, where $\varepsilon\in\{0,1\}$. Query the maximum of $\eta_{2j+\varepsilon}-j$ over $k+1\leq j\leq k+d$ and add $k-2a-q-2c$. Empty intervals are handled directly. For each left endpoint, scan to the right and update the minimum and maximum. Over all left endpoints this takes quadratic time.

\subsection[An algorithm for induced path partition]{An $O(n^4)$ algorithm for induced path partition}
\label{subsec:chain-partition}

Use $\eta=\lambda$. For each $D$ with $0\leq D\leq m$, let $H_D$ be the largest integer $h$ such that $0\leq h\leq\min\{r,\lfloor(m-D)/2\rfloor\}$ and $P_D(h)+h\leq r$. Set $H_D=0$ when no positive $h$ satisfies the condition. The sequence $P_D(h)$ is nondecreasing, so the feasible values form an initial interval. Maintaining the prefix maximum while scanning $h$ computes $H_D$ in $O(N)$ time. Computing all these bounds therefore takes $O(N^2)$ time.

Now enumerate $a,q,c,d$, with $q\geq1$. Discard a choice if $C>r$ or $D>m$. Put $s=r-C$, so that the bottom-side equation forces $p=s-h$. Compute $A$ and $B_0$ using Lemma~\ref{lem:chain-fixed-tests}. The constraints $A\leq p\leq B_0$ become $s-B_0\leq h\leq s-A$. The final-family condition becomes $P_D(h)+h\leq r$, and the remaining top-side constraint is $D+2h\leq m$. Consequently, the feasible values of $h$ are exactly the integers in $[L,U]$, where $L=\max\{0,s-B_0\}$ and $U=\min\{s-A,\lfloor(m-D)/2\rfloor,H_D\}$.

The number of paths in this partition is $p+a+q+c+d+h+m-D-2h$. After substituting $p=s-h$, it is $N-2a-3q-2c-2d-2h$. This quantity decreases with $h$. Thus, if $L\leq U$, the best choice for the fixed quadruple is $h=U$ and $p=s-U$. If $L>U$, the quadruple is infeasible. Each quadruple is processed in constant time.

We also check the two normal forms without $N$-paths. Let $\varepsilon\in\{0,1\}$ indicate the presence of the central edge. Enumerate $a,h\geq0$, set $p=r-2a-\varepsilon-h$, and discard the choice unless $p\geq0$ and $a+\varepsilon+2h\leq m$. Its outer $\Lambda$-paths are $(b_{p+2i-1},t_i,b_{p+2i})$ for $1\leq i\leq a$. If $\varepsilon=1$, its central edge is $(b_{p+2a+1},t_{a+1})$. Its final $V$-paths are $(t_{a+\varepsilon+2i-1},b_{p+2a+\varepsilon+i},t_{a+\varepsilon+2i})$ for $1\leq i\leq h$. The remaining vertices are singletons in the same positions as before.

The corresponding tests are $\lambda_i\leq p+2i-1$ for $1\leq i\leq a$, the test $\lambda_{a+1}\leq p+2a+1$ if $\varepsilon=1$, and $\lambda_{a+\varepsilon+2i}\leq p+2a+\varepsilon+i$ for $1\leq i\leq h$. The same interval tables answer these tests in constant time. The number of paths is $m+p-h$, equivalently $N-2a-\varepsilon-2h$. These two forms take $O(N^2)$ time in total.

\begin{algorithm}[t]
	\DontPrintSemicolon
	\KwIn{A chain graph $G$ with $n$ vertices.}
	\KwOut{A minimum induced path partition of $G$.}
	Reserve each isolated vertex as a singleton and compute the ordered bipartition of the remaining graph\;
	\If{no vertex remains}{\Return the reserved singletons\;}
	Build the interval-extremum tables for $\lambda$ and compute all $H_D$\;
	Initialize the best solution with all singleton paths\;
	\For{each quadruple $(a,q,c,d)$ with $q\geq1$, $C\leq r$, and $D\leq m$}{
		Compute $A,B_0,s,L,U$ as in Subsection~\ref{subsec:chain-partition}\;
		\If{$L\leq U$}{Set $h=U$ and $p=s-U$ and retain the counters if their path count is smaller\;}
	}
	Check the forms without $N$-paths for every valid $(\varepsilon,a,h)$ and update the best counters\;
	Construct the paths from the best counters and append the reserved singletons\;
	\Return the resulting partition\;
	\caption{Minimum induced path partition on a chain graph}
	\label{alg:chain-partition}
\end{algorithm}

\begin{proof}[Proof of the partition result]
	Every accepted choice constructs an induced path partition by the explicit placement and its edge and nonedge tests. Conversely, the normal-form theorem guarantees an optimal partition among the three forms considered. For a fixed quadruple in the form with $N$-paths, the algorithm considers its best feasible completion by choosing $h=U$. It also checks every choice for the two simpler forms. Taking the smallest value is therefore optimal.

	There are $O(N^4)$ quadruples. The preprocessing and the simpler forms take $O(N^2)$ time, so the total running time is $O(N^4)$. The counters of the best choice determine its canonical partition, which we construct in $O(N)$ additional time. Finally append the reserved isolated singletons. Since $N\leq n$, this proves the partition part of Theorem~\ref{thm:chain-faster-main}.
\end{proof}

\subsection{Reducing induced cover to partitions with repeated extremal vertices}
\label{subsec:chain-cover-normalization}

We use the extremal-vertex normalization of Chakraborty et al.~\cite[Lemma~14]{ChakrabortyEtAl2024}. We include a proof for induced paths and make the conversion back from false twins explicit.

\begin{lemma}
	\label{lem:chain-extremal}
	There is a minimum induced path cover of $G$ in which every vertex outside $\{t_1,b_r\}$ belongs to exactly one path. For $0\leq x,y\leq N-1$, let $G_{x,y}$ replace $t_1$ by an independent set of $x+1$ copies and $b_r$ by an independent set of $y+1$ copies. Two copies are adjacent exactly when their original vertices are adjacent. Then $\indpc(G)=\min_{0\leq x,y\leq N-1}\indpp(G_{x,y})$.
\end{lemma}

\begin{proof}
	Choose a minimum cover minimizing the total number of repeated occurrences outside $\{t_1,b_r\}$. Suppose that a vertex $v$ outside this set occurs more than once. If it is an endpoint of a nontrivial path, deleting that occurrence preserves the cover and decreases the chosen measure, a contradiction. If it is a singleton path, discard that redundant path, contradicting the minimum cardinality. Thus all its occurrences must be internal.

	Suppose that $v\in T$. An induced path containing $v$ internally avoids $t_1$. Indeed, the only possible exception would be a $P_4$ with $t_1$ as its other top vertex, but $N(v)\subseteq N(t_1)$ would then create an endpoint chord. Replace one internal occurrence of $v$ by $t_1$. Both incident edges are preserved by neighbourhood inclusion. For a $P_4$, its endpoint nonedge is unchanged, and no other chord can arise. The modified path is therefore induced. Since another occurrence still covers $v$, this reduces the chosen measure without increasing the number of paths, a contradiction. The argument for $v\in B$ uses $b_r$ and is symmetric. This proves the normalization.

	Replace the occurrences of $t_1$ and $b_r$ in a normalized optimal cover by distinct copies. This gives an induced path partition of some $G_{x,y}$. There is a cover with $N$ singleton paths, so an optimum has at most $N$ paths. Thus $x,y\leq N-1$ suffice.

	Conversely, take an induced path partition of any $G_{x,y}$ and identify the copies with their originals. A path containing distinct originals remains induced because adjacency between distinct originals is unchanged. If a path contains two copies of one original vertex, those copies are nonadjacent false twins. They can occur together only as the two endpoints of a $P_3$: in a $P_4$, equal neighbourhoods would create a chord. Replace such a $P_3$ by the edge joining its original endpoint to its centre. This preserves all original vertices covered by that path. The resulting paths cover $G$ and their number does not increase. These two conversions prove the equality.
\end{proof}

The definition of $G_{x,y}$ includes all edges between the two sets of copies, since $t_1b_r\in E(G)$. It remains a chain graph. Place the $x+1$ copies of $t_1$ first in the top order and the $y+1$ copies of $b_r$ last in the bottom order. The augmented threshold sequence has length $m+x$ and is $\widehat\lambda^x_j=1$ for $j\leq x+1$, and $\widehat\lambda^x_j=\lambda_{j-x}$ for $j>x+1$. It does not depend on $y$. Removing isolated vertices before this construction ensures that every original top vertex is adjacent to $b_r$ and to its added copies.

\subsection[Optimizing the cover multiplicities]{Optimizing the cover multiplicities in $O(n^5)$ time}
\label{subsec:chain-cover}

Fix $x$ and the four counters $a,q,c,d$, with $q\geq1$, and put $\ell=m+x$. As before, $C=2a+2q+2c+d$ and $D=a+2q+c+2d$. Discard choices with $C>r+N-1$ or $D>\ell$. Compute $A$ and $B_0$ with $\eta=\widehat\lambda^x$, and put $M=\lfloor(\ell-D)/2\rfloor$. For $0\leq h\leq M$, abbreviate $P_{x,D}(h)=\max_{1\leq i\leq h}(\widehat\lambda^x_{D+2i}-i)$, with $P_{x,D}(0)=-\infty$.

The bottom-side equation in $G_{x,y}$ is $r+y=p+C+h$. Thus $y\geq0$ is equivalent to $p\geq r-C-h$, and $y\leq N-1$ is equivalent to $p\leq r+N-1-C-h$. By Lemma~\ref{lem:chain-fixed-tests}, the least possible $p$ for a fixed $h$ is $p(h)=\max\{A,r-C-h,P_{x,D}(h)-C\}$. Such an $h$ is feasible exactly when $0\leq h\leq M$, $p(h)\leq B_0$, and $p(h)\leq r+N-1-C-h$. Once $h$ is chosen, use $p=p(h)$ and $y=p+C+h-r$.

The number of paths is $\ell+p-q-d-h$. Therefore, for the fixed counters, it remains to minimize $p(h)-h$. We now show how to do this in constant time after preprocessing.

\subsection*{The feasible interval}
For the current pair $(x,D)$, let $P(h)=P_{x,D}(h)$ and $W(h)=P(h)+h$, with $W(0)=-\infty$. Both sequences are nondecreasing. For an integer $z$, write $\operatorname{last}_P(z)=\max\{h\in\{0,\ldots,M\}:P(h)\leq z\}$ and define $\operatorname{last}_W(z)$ analogously. The index $0$ belongs to each set. Also put $R=r-C$ and $S=r+N-1-C$.

If $A>B_0$, the choice is infeasible. Otherwise its feasible integers are exactly $[L,U]$, where $L=\max\{0,R-B_0\}$ and $U=\min\{M,S-A,\operatorname{last}_P(B_0+C),\operatorname{last}_W(r+N-1)\}$. To verify this, expand the two upper bounds on the three terms defining $p(h)$. The inequality $p(h)\leq B_0$ gives $A\leq B_0$, $h\geq R-B_0$, and $P(h)\leq B_0+C$. The inequality $p(h)\leq S-h$ gives $h\leq S-A$ and $P(h)+h\leq r+N-1$. Its remaining condition, $R\leq S$, always holds. This proves the interval description.

\subsection*{Optimizing over two ranges}
Let $\operatorname{first}_P(z)=\min\{h\in\{0,\ldots,M\}:P(h)\geq z\}$, with value $M+1$ if the set is empty, and define $\operatorname{first}_W(z)$ in the same way. Put $K=\max\{\operatorname{first}_P(A+C),\operatorname{first}_W(r)\}$.

The term $P(h)-C$ is at least both $A$ and $r-C-h$ precisely when $P(h)\geq A+C$ and $W(h)\geq r$. By monotonicity, this happens exactly for $h\geq K$. For $h<K$, we consequently have $p(h)-h=\max\{A-h,R-2h\}$, a strictly decreasing function of the integer $h$. If $[L,U]$ meets this range, its best choice is $h_0=\min\{U,K-1\}$, provided $h_0\geq L$.

For $h\geq K$, the objective is $p(h)-h=P(h)-h-C$. Define $Q(h)=P(h)-h$ for $1\leq h\leq M$. A stored interval-minimum query on $Q$ gives the best choice $h_1$ in $[\max\{L,K\},U]$, when this interval is nonempty. Notice that $K\geq1$, so $Q(0)$ is never needed. Compare the at most two candidates $h_0$ and $h_1$ using $\ell+p(h)-q-d-h$. The better of the feasible candidates minimizes the number of paths for these counters.

\subsection*{Preprocessing and enumeration}
For each fixed $x$, build the interval-extremum tables of $\widehat\lambda^x$ from Subsection~\ref{subsec:chain-tests} in $O(N^2)$ time. Process $D=0,\ldots,m+x$ one at a time. For the current $(x,D)$, construct $P$ and $W$, the four first- and last-index tables, and all interval minima of $Q$, storing an attaining index with each minimum.

Only $O(N)$ integer thresholds are needed for the first- and last-index tables. After rejecting $A>B_0$, we have $0\leq A\leq B_0\leq r$, and $C\leq r+N-1$. Thus all thresholds used above lie between $0$ and $3N$. Scanning the monotone sequences for each such threshold takes at most $O(N^2)$ time. The interval minima of $Q$ can also be computed in $O(N^2)$ time. Each later query then takes constant time.

For fixed $x$ and $D$, enumerate $q,c,d\in\{0,\ldots,3N\}$ and set $a=D-2q-c-2d$. Discard the choice unless $q\geq1$, $a\geq0$, and $C\leq r+N-1$. The value of $D$ already guarantees the top-index bounds. Compute $A,B_0,L,U,K$ and the two candidates in constant time. Every quadruple with this value of $D$ is considered exactly once. There are $O(N^3)$ triples per pair $(x,D)$ and $O(N^2)$ such pairs. The enumeration takes $O(N^5)$ time in total, including the $O(N^4)$ time spent preprocessing all pairs.

The normal forms without $N$-paths are checked separately. For each $x$, enumerate $y\in\{0,\ldots,N-1\}$, $a,h\in\{0,\ldots,3N\}$, and $\varepsilon\in\{0,1\}$. Use the simpler-form tests from Subsection~\ref{subsec:chain-partition}, replacing $r,m,\lambda$ by $r+y,m+x,\widehat\lambda^x$. Set $p=r+y-2a-\varepsilon-h$, discard out-of-range choices, and evaluate the $m+x+p-h$ paths of each valid choice. All tests are constant-time interval queries, so these forms take $O(N^4)$ time over all $x$.

\begin{algorithm}[t]
	\DontPrintSemicolon
	\KwIn{A chain graph $G$ with $n$ vertices.}
	\KwOut{A minimum induced path cover of $G$.}
	Reserve isolated vertices, compute the ordered bipartition, and let $N=r+m$\;
	\If{$N=0$}{\Return the reserved singletons\;}
	Initialize the best solution with all singleton paths\;
	\For{$x=0,\ldots,N-1$}{
		Build the interval-extremum tables for $\widehat\lambda^x$\;
		\For{$D=0,\ldots,m+x$}{
			Build $P,W$, the first- and last-index tables, and the interval minima of $Q$\;
			\For{each triple $(q,c,d)$ with $q\geq1$}{
				Set $a=D-2q-c-2d$ and discard invalid counters\;
				Compute $A,B_0,L,U,K$ and the at most two candidates $h_0,h_1$\;
				For each feasible candidate, recover $p=p(h)$ and $y=p+C+h-r$ and update the best counters\;
			}
		}
		Check all forms without $N$-paths for this $x$ and update the best counters\;
	}
	Construct the best augmented partition, identify copies with their originals, and shorten any resulting repeated-original $P_3$ to an edge\;
	Append the reserved singleton paths and \Return the resulting cover\;
	\caption{Minimum induced path cover on a chain graph}
	\label{alg:chain-cover}
\end{algorithm}

\begin{proof}[Proof of the cover result]
	By Lemma~\ref{lem:chain-extremal}, some augmented graph $G_{x,y}$ has a minimum induced path partition with exactly $\indpc(G)$ paths. The canonical normal-form theorem applies to this graph. If such an optimal partition has no $N$-paths, its counters are examined by the simpler-form enumeration. Otherwise, the algorithm examines its $x,D,q,c,d$ and recovers its value of $a$.

	For these fixed counters, the feasible-interval calculation includes exactly those $h$ admitting an allowed $p$ and an allowed multiplicity $y$. Choosing the smallest $p=p(h)$ is optimal for that $h$, since the number of paths increases with $p$. The two-range calculation then finds the best feasible $h$. Thus the algorithm finds a partition at least as good as the chosen optimal augmented partition. Conversely, every accepted candidate is an induced path partition of an allowed $G_{x,y}$ and yields a cover of $G$ by Lemma~\ref{lem:chain-extremal}. Hence its value cannot be below $\indpc(G)$, and the minimum returned value is exact.

	The enumeration takes $O(N^5)$ time. The best counters determine both the augmented graph and its canonical partition.

	The augmented graph has at most $N+2(N-1)$ vertices, so we can list the paths in $O(N)$ time. Identify the copies and shorten a path with repeated originals as in Lemma~\ref{lem:chain-extremal}. Finally add the reserved isolated singletons. This proves the cover part of Theorem~\ref{thm:chain-faster-main}.
\end{proof}

\subsection{Consequences for isometric paths}

\begin{corollary}
	\label{cor:chain-isometric-faster}
	On an $n$-vertex chain graph, a minimum isometric path partition can be found in $O(n^4)$ time, and a minimum isometric path cover can be found in $O(n^5)$ time.
\end{corollary}

\begin{proof}
	Every isometric path is induced, and every induced path in a chain graph is isometric, as shown in Subsection~\ref{subsec:chain-canonical}. Thus the feasible covers coincide, as do the feasible partitions. Apply Theorem~\ref{thm:chain-faster-main}.
\end{proof}

Corollary~\ref{cor:chain-isometric-faster} addresses the faster-algorithm question of Chakraborty et al.~\cite[Section~6]{ChakrabortyEtAl2024} for chain graphs. Their normal forms supply the structure of an optimum. The improvement comes from optimizing the remaining counters and vertex multiplicities.

\section{Conclusion}\label{sec:conclusion}

The distance-hereditary algorithm rests on a restriction on how an induced path crosses a cut. If it crosses twice, the two pieces on one side must be anticomplete and the other side contributes a single vertex. We can therefore keep the two pieces together as the decomposition is processed. For covers, choosing a minimum cover with private endpoints gives the local bound needed to match the $O(n^9)$ partition algorithm. On cographs, every unfinished piece is a vertex or a pair of nonadjacent vertices. Grouping the possible joins reduces the running time to $O(n^5)$ for both problems.

For chain graphs, the main question is how quickly one can find the best partition in the known normal form. Its feasible intervals give an $O(n^4)$ partition algorithm, and optimizing the multiplicity of an extremal vertex gives an $O(n^5)$ cover algorithm. Can either problem be solved in quadratic time? For distance-hereditary graphs, a faster way to combine two child tables might improve the $O(n^9)$ bound. Extending the method to isometric paths beyond this class would also require detecting shortcuts through vertices outside the current subgraph.

\bibliographystyle{plain}
\bibliography{IPC_ref}

\end{document}